\documentclass[final,3p]{elsarticle}
\usepackage{amsmath,amssymb,amsthm,booktabs,array,graphicx}
\usepackage[hidelinks]{hyperref}
\hypersetup{pdftitle={Tight Bounds for Online TSP on the Half-Line},
 pdfauthor={Tianhang Lu, Runtian Ren, Shengcai Liu},
 pdfsubject={Optimal deterministic competitive ratio for the open online traveling salesperson problem}}
\newtheorem{theorem}{Theorem}
\newtheorem{lemma}[theorem]{Lemma}
\newcommand{\OPT}{\operatorname{OPT}}

\newcommand{\RR}{\mathbb{R}_{\geq 0}}
\newcommand{\QQ}{\mathbb{Q}}
\newcommand{\poly}{\mathcal P}
\newcommand{\parthead}[1]{\par\smallskip\noindent\emph{#1.}\enspace}
\makeatletter
\let\ps@pprintTitle\ps@plain
\makeatother
\begin{document}
\begin{frontmatter}
\title{Tight Bounds for Online TSP on the Half-Line}
\author{Tianhang Lu}
\author{Runtian Ren}
\author{Shengcai Liu}
\address{Guangdong Provincial Key Laboratory of Brain-Inspired Intelligent Computation,\\
 Department of Computer Science and Engineering,\\
 Southern University of Science and Technology, Shenzhen 518055, China\\
 \href{mailto:liusc3@sustech.edu.cn}{\textnormal{liusc3@sustech.edu.cn}}}
\begin{abstract}
A server starts at the origin of the nonnegative half-line. Requests specify
locations and release times. The server moves at speed at most one and may
finish anywhere. We prove that the optimal deterministic competitive ratio
for minimizing the last service time is the unique positive root \(c\) of
\(4c^4+3c^2-16c-12=0\), with \(c\approx 1.6588\). An adversary needs at most four
requests. It releases a left request when the server crosses a prescribed
line in time and space, then uses the first visit to the right endpoint to
choose a continuation. The matching algorithm uses preemptible trips to the
outstanding extremes. A wait indexed by the position of a pending left
request controls when the server can depart to the right. At the critical
ratio the least wait needed to handle a later request and the largest wait
affordable on an earlier prefix coincide. The upper bound holds for every
finite real input, including simultaneous releases and repeated requests
at the same location. Exact algebraic certificates accompany the proof.
\end{abstract}
\end{frontmatter}

\section{Introduction}\label{sec:intro}
If all requests on a half-line are known and available at time zero, an
optimal open tour simply runs from the origin to the farthest request.
Release times change even this elementary geometry. A server can pass a
site just before a request appears there. Returning at once delays every
request farther out, while continuing outward makes a later return more
expensive. In the online traveling salesperson problem (TSP), the server
learns each location only when its request is released. We compare its
completion time with that of a server that knows the entire input in
advance. Both servers start at the origin, have speed at most one,
and may finish at their last request.

The first decision arises before either server has a request to serve.
Suppose the first release occurs at time \(t>0\), when the online server
is at \(x\). A single request at the origin gives an online finish of at
least \(t+x\). A single request at \(t\) gives a finish of at least
\(2t-x\). Offline can finish at \(t\) in either case. Thus a
\(\rho\)-competitive server must already satisfy
\[
            (2-\rho)t\le x\le(\rho-1)t
\]
on an empty history. Traveling at half speed balances these two inputs.
Once requests are pending on both sides of the server, reaching the
midpoint is no longer enough. The next release can make it advantageous
to have visited one of the two sites already. This dependence on the
order and time of earlier visits is the obstacle to a sharp bound.

\subsection{Previous bounds}
Ausiello et al.~\cite{aus} studied online TSP with release times in
both its open and closed forms. The endpoint condition matters even on
a ray. In the closed problem a server that reaches a distant request
must eventually traverse the whole interval back to the origin. Blom
et al.~\cite{blom} proved that the optimal ratio against the conventional
adversary in that setting is \(3/2\). An open tour can finish at either
extreme, and its best choice can change with the last release.

Two early upper bounds for the open half-line came from algorithms on
the whole real line. To see why they apply, run a line algorithm on
nonnegative requests and project its path onto the ray by
\(x\mapsto\max\{x,0\}\). The projection preserves visits to every
requested site and respects the speed limit. The same projection gives
equality of the two offline optima on these inputs.
Lipmann's \emph{Wait and Anticipate} algorithm gave an upper bound of
\(2.06\). He also constructed a half-line adversary giving a lower
bound of approximately \(1.6272\)~\cite[Theorems 3.7 and 4.8]{lipmann}.
Bjelde et al.\ determined the exact ratio on the whole line, approximately
\(2.0346\), improving the inherited upper bound. The result appeared at
SODA~\cite{bjelde17} and subsequently in journal form~\cite{bjelde}.
Their matching lower-bound construction uses requests on both sides of
the origin. The half-line therefore still required its own adversary.

\begin{figure}[tbp]
\centering\includegraphics[width=.96\linewidth]{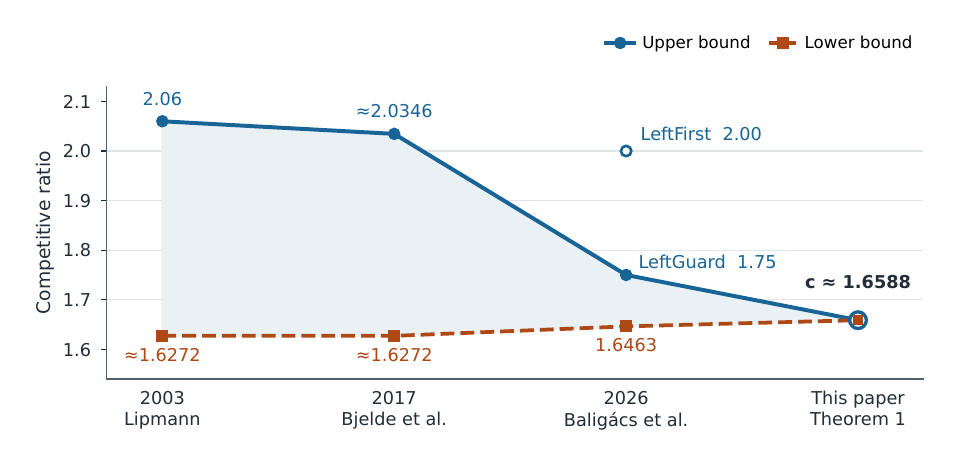}
\caption{Bounds on the optimal deterministic ratio for open online TSP on
the half-line. The first two upper bounds come from algorithms on the
line~\cite{lipmann,bjelde17,bjelde}. The open circle marks
\textsc{LeftFirst}, reported together with \textsc{LeftGuard} and the
lower bound \(1.6463\) in~\cite{bdt}. Horizontal positions indicate
successive works. The two bounds coincide at the final marker.}
\label{fig:bounds-history}
\end{figure}

Balig\'acs, Disser, and Thelen~\cite{bdt} analyzed two policies for the
ray. \textsc{LeftFirst} serves outstanding requests to the left first
and is \(2\)-competitive. \textsc{LeftGuard} limits both the server's
distance from the origin and the time it can postpone a pending left
request. At parameter \(3/4\) its position is at most \(3t/4\) at time
\(t\), and its competitive ratio is \(7/4\), the best in this family.
The same paper established a general lower bound of \(1.6463\).
Figure~\ref{fig:bounds-history} shows these results together with the
value proved here.

\subsection{Our result}
A single algebraic number gives the optimal ratio over all finite
inputs. An adversary can force that ratio with at most four requests.

\begin{theorem}\label{thm:main}
Let \(c\) be the unique positive root of
\begin{equation}
 \poly(c)=4c^4+3c^2-16c-12=0.                       \label{eq:quartic}
\end{equation}
There is a deterministic online algorithm on the half-line with completion
time at most \(c\,\OPT(\sigma)\) for every finite request sequence \(\sigma\).
For every deterministic online algorithm there is a sequence of at most
four requests of positive optimum on which its completion time is at
least \(c\,\OPT(\sigma)\). Thus \(c\) is the optimal competitive ratio,
with \(c\approx 1.6588\).
\end{theorem}

The matching algorithm uses \(O(n^2)\) arithmetic operations and
\(O(n)\) storage for \(n\) requests. It also runs in polynomial bit
time on rational inputs. There is no computational restriction on the
algorithm in the lower bound.

\subsection{Related routing models}
The offline problem on the line helps isolate the cost of learning a
request at its release. When all locations and release times are given
in advance, Psaraftis et al.~\cite{shoreline} compute a route of minimum
completion time by a quadratic-time dynamic program. Instantaneous
service matters here. For integer data, Tsitsiklis~\cite{tsitsiklis}
proved that deciding whether a route can meet a given completion time
is NP-complete on the line when jobs can have nonzero processing times,
even with release times alone.

The geometry and the objective also affect what a server can gain by
waiting. On a general metric, Bonifaci and Stougie~\cite{bonifaci}
gave a \(1+\sqrt{2}\) upper bound for a single server with a free
endpoint. On a circle the server can approach a requested point from
either direction. Jawgal et al.~\cite{jawgal} analyzed this setting for
both open and closed tours. A different objective puts pressure on the
server to respond to every release quickly. Krumke et al.~\cite{flowtime}
studied the maximum time any request spends waiting for service on
the line and obtained a constant competitive ratio against a
non-abusive adversary. Jaillet and Lu~\cite{flexibility} obtained a
tight ratio of \(2\) on the half-line for a server that returns to the
origin and may reject requests. The cost is the return time plus the
penalties for the rejected requests.

Waiting before committing to a route also arises in online dial-a-ride.
Each request there specifies a pickup and a delivery, as in the
single-server model of Feuerstein and Stougie~\cite{fire}. A TSP
visit is the special case in which these two sites coincide.
For return-to-origin dial-a-ride, Ascheuer et al.~\cite{asc} introduced
\textsc{Smartstart}, which compares the time already elapsed with the
duration of a proposed schedule before departing. Birx and
Disser~\cite{smart} gave a tight analysis of this waiting rule for open
dial-a-ride on the line. Birx, Disser, and Schewior~\cite{openride}
then proved that the lower bound for non-preemptive transport on the
line exceeds the optimal open TSP ratio there. Balig\'acs et al.~\cite{lazy}
analyzed \textsc{Lazy}, which can interrupt a schedule on a new release,
both in general metrics and on the half-line.

Advance information changes the comparison even when the geometry and
the endpoint convention are fixed. Jaillet and Wagner~\cite{advance}
allow a request to be disclosed before the time at which it can be served.
Bampis et al.~\cite{known} give the server all request locations at time
zero and reveal their release times online. For open tours on the
half-line they proved a lower bound of \(4/3\) and gave a polynomial-time
\(13/9\)-competitive algorithm. With fallible location predictions on
the whole line, Gouleakis et al.~\cite{gouleakis} also considered
predicting which request an optimal open tour serves last.
Bampis et al.~\cite{rings} analyzed location predictions on general
metrics and gave polynomial-time algorithms on rings, trees, and flowers.
Hu et al.~\cite{predict} considered forecasts that include both the
locations and arrival times of requests. In Theorem~\ref{thm:main} the
server first learns both pieces of information when a request arrives.

\subsection{Proof overview}
Two choices drive the adversary. The first is where to place the left
request while a right request at 1 remains pending. The second is when
to release one more request after observing which endpoint the server
visits first. Both choices depend on the same constants that limit how
long the algorithm can wait. For a trial ratio \(u\) near \(c\), set
\begin{equation}
 b(u)=\frac{3}{2(u-1)},\qquad
 w(u)=\frac{b(u)+1/2}{u},\qquad \lambda(u)=2-w(u).
 \label{eq:trial}
\end{equation}
The adversary places the left request at \(q=\lambda(c)\), about
\(0.3260\), when \(t+p(t)\) reaches a prescribed value, where \(p(t)\)
is the server's position. This sum fixes the earliest time at which the
server can reach \(q\) by turning left. A server that serves \(q\) first
can be forced to revisit it while 1 is still pending. If the server serves
1 first, the adversary branches on its arrival time. An early arrival
permits a new right request at \((t,t)\). One offline route reaches it at
release and collects \(q\) on the way back. Another serves \(q\) at
its release and finishes on the right. Following a late
arrival, the next right location is chosen from the online server's
observed position. When that location is revealed, serving \(q\) first
already costs the required ratio. Serving the new right request first
leaves room for one final release. The time separating the early and late
branches is \(f=(1-(3-c)q)/(2c-3)\), about \(1.7719\).

For the upper bound, consider a pending left request at \(\ell\) and a
right endpoint \(R\). A quick departure for \(R\) looks attractive if the
input stops, but a new right endpoint may arrive while \(\ell\) is still
pending. The policy can delay the first rightward crossing of its current
position by an amount depending on \(\ell/R\). To see how much delay is
affordable, trace the surviving left request back to the decision that
sent the server right. A replacement of the right endpoint sends the
server back toward that request. Thus only the original outward detour
needs to be charged. Its cost depends on the order in which a single
offline trajectory visits the left request, the old right endpoint and
the new one.

With \(R=1\), the algorithm uses \(q\) as a cutoff for left requests and
\(f\) as a cap on the delayed arrival at the right endpoint. The two
estimates that determine this cap come from different visit orders.
After a departure to the right, the algorithm needs enough time in
reserve for a new far request. This gives the threshold
\((1-(3-u)\lambda(u))/(2u-3)\). If the offline server visited the left
request before the old right endpoint, a comparison with three offline
visits limits how long the algorithm can wait. Subtracting the first
threshold from this second limit gives
\begin{equation}
 u\frac{3(u-1)+(3-u)\lambda(u)}2+(2-u)\lambda(u)+u-2
 -\frac{1-(3-u)\lambda(u)}{2u-3}
 =\frac{\poly(u)}{4u(2u-3)}.                         \label{eq:gap}
\end{equation}
With \(R=1\), only \(q<\ell<q+f-c\) can trigger the extra wait.
At the upper endpoint the initial sweep already supplies the required
delay. The strict lower endpoint gives a strict inequality in the
return estimate even at the root of~\eqref{eq:quartic}.

Section~\ref{sec:adversary} proves the four-request lower bound.
Section~\ref{sec:policy} defines the algorithm. Sections~\ref{sec:motion}
and~\ref{sec:completion} reduce the upper bound to visits on one physical
offline trajectory and to a finite collection of linear inequalities.
Appendix~\ref{app:checks} gives the exact verification method, the case
tables, and a worked certificate. The supplied certificate weights can
be checked without solving any linear programs.

\section{Model and preliminary observations}\label{sec:model}
An input is a finite sequence of requests \((a_i,x_i)\in\RR^2\), ordered
by release time. A path \(p:\RR\to\RR\) starts at \(p(0)=0\) and is
1-Lipschitz. Request \(i\) is served at the first \(t\ge a_i\) for which
\(p(t)=x_i\). Concurrent eligible requests at the same site are served
together. The completion time is the last service time, zero on the empty
input, and infinite if a request remains unserved. The offline optimum
\(\OPT\) is the minimum over feasible paths with knowledge of the whole
input. To attain the minimum, take the best of the finitely many orders
of designated visits, making each visit as early as the release and
travel time allow. Incidental service along the way is permitted.
A deterministic online algorithm sees each request at its release
and does not know the final number of requests. Paths with a common
history up to an announcement have the same position at that announcement.
We allow waiting, fractional speed, and changes of direction.
For a deterministic algorithm \(\mathcal A\), its competitive ratio is the
least \(\rho\) such that \(T_{\mathcal A}(\sigma)\le\rho\,\OPT(\sigma)\)
on all finite inputs. We take the infimum over algorithms to define the
optimal ratio. Section~\ref{sec:adversary} also treats an additive constant.

Write \(s_i=\max(a_i,x_i)\) for the \emph{effective release time}. A path from
the origin cannot reach \(x_i\) before \(x_i\), so changing \(a_i\) to
\(s_i\) preserves service feasibility on every fixed path. An algorithm
may buffer each request until \(s_i\). At ties it may use any fixed order
consistent with the information then available, for example input order.
Equivalently one may formulate the whole problem with releases satisfying
\(a_i\ge x_i\). Indeed any policy on these inputs extends to raw inputs by
buffering. Applying the lower bound to that extension and taking effective
times produces a witness of the same size and the same cost on the
restricted domain.

Fix any offline trajectory finishing at time \(O\). If it serves
\((s,x)\) and \((t,y)\) with \(s\le t\), it satisfies
\begin{equation}
 O\ge t,\qquad O\ge s+|y-x|.                          \label{eq:pair}
\end{equation}
Both inequalities follow from the release times and the distance between
the two visits, in either order. In the upper bound all comparisons
involving three requests use visits on this same trajectory.

\section{A four-request adversary}\label{sec:adversary}
Fix \(c\) from~\eqref{eq:quartic} and put
\[
 \gamma=c-1,\qquad b=b(c),\qquad w=w(c),\qquad k=w-1,\qquad
 q=2-w,\qquad Y=\frac{3/2-2\gamma}{3/2-\gamma}.
\]
In particular \(c(1+k)=b+1/2\) and \(0<Y<q<1/2\). For a fixed
deterministic algorithm, consider its trajectory when the adversary stops
issuing requests. A new request selected at a time on this trajectory
preserves the position at that time. Thus every branch below specifies
an ordinary finite input for the fixed algorithm.

\subsection{Two stopping rules}
\begin{figure}[tb]
\centering\includegraphics[width=.78\linewidth]{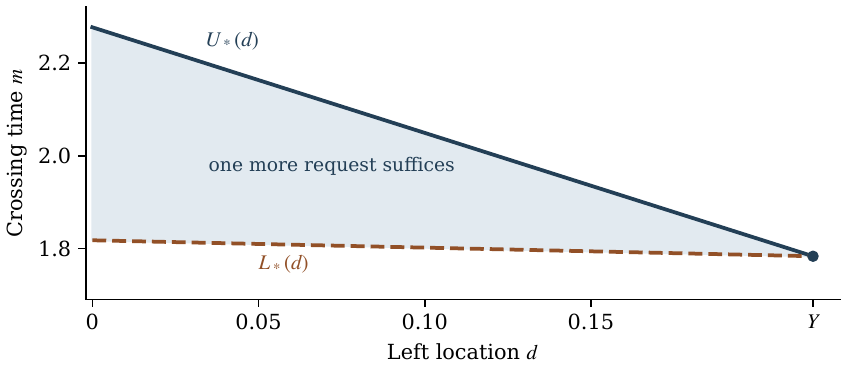}
\caption{Normalized release times for the extra request in
Lemma~\ref{lem:mid}. If the server crosses \((1+d)/2\) while its time lies
between the curves, the adversary can release at \(d\). The curves meet
at \(Y\).}\label{fig:mid}
\end{figure}

The first rule applies after the server has reached a left location while
a far request at \(B>0\) is pending. We may change the units of length
and time by the factor \(B\) when analyzing this trajectory. For
\(0\le y\le Y\) define
\[
 L_*(y)=c(2-y)-\tfrac32(1-y),\qquad
 U_*(y)=\frac{3(1-y)}{2\gamma}.
\]
The inequality \(L_*(y)\le U_*(y)\) is equivalent to
\(\gamma(2-y)\le\tfrac32(1-y)\), with equality at \(Y\).
Figure~\ref{fig:mid} shows the crossing times between the two bounds.

\begin{lemma}\label{lem:mid}
Suppose the server is at \(\ell<B/2\) at time \(s\), a request at \(B\)
is pending, and all requests of the prefix have been released. Suppose
the prefix has offline cost at most \((1+k)B\). A second feasible offline
path goes directly to \(B\) at time \(B\), then left, and has served the
entire prefix by the time it reaches \(yB\) from the right. If
\[
 0<y\le Y,\qquad s-\ell\ge(2\gamma-\gamma y)B,
\]
then stopping, or adding one request, gives a ratio of at least \(c\).
\end{lemma}
\begin{proof}
Use units with \(B=1\). Suppose the online server crosses \((1+d)/2\)
at time \(m\) before serving 1, with \(0\le d\le y\). Release a request
at \(d\) at that time. The two unserved points \(d,1\) are equidistant,
so the online cost is at least \(m+3(1-d)/2\). The second offline path
finishes by \(\max\{m,2-d\}\), waiting at \(d\) if necessary. The lower
estimate on the ratio is at least \(c\) whenever
\(L_*(d)\le m\le U_*(d)\).

Suppose stopping on the prefix gives a ratio strictly below \(c\).
Every crossing of \(1/2\) before service of 1 then occurs before
\(c(1+k)-1/2=U_*(0)\). After time \(s\), the first crossing of
\((1+y)/2\) occurs at or after
\(s-\ell+(1+y)/2\ge L_*(y)\). Look back to the last crossing of \(1/2\)
before this time. If it occurs at or after \(L_*(0)\), use \(d=0\).
Otherwise \(t-L_*(2p(t)-1)\) changes from negative to nonnegative between
these two crossings. Continuity gives a zero while \(d=2p(t)-1\)
belongs to \([0,y]\), as required.
\end{proof}

The second rule uses an offline path already heading right. With
\((h,\ell)\) and \((B,B)\) released, a server that goes too far right
before serving \(\ell\) must cross the midpoint between \(\ell\) and
that offline path.

\begin{lemma}\label{lem:order}
Let \(h<B\), \(\ell<B\), and \(p(h)\le(B+\ell)/2\). Suppose a feasible
offline trajectory leaves \(\ell\) at \(h\) and finishes the prefix at \(B\)
at time \(U=h+B-\ell\). If \(\tfrac32(B-\ell)\ge\gamma U\), then either
the online path with no further releases serves \((h,\ell)\) before
\((B,B)\), or the adversary achieves ratio \(c\) by stopping or by adding
one request.
\end{lemma}
\begin{proof}
If the online path never finishes the prefix, the adversary stops.
Assume the path serves \(B\) first. The left request is pending at
\(U\), since it cannot be served after \(B\) before \(2B-\ell>U\).
If both are pending at \(U\) and \(p(U)<(B+\ell)/2\), their prescribed
order takes at least another \(3(B-\ell)/2\), so we stop. If \(B\) has
already been served, its service time was at least \(h+B-p(h)\), so
\(p(U)\ge B+\ell-p(h)\ge(B+\ell)/2\). In the remaining cases we
therefore have \(p(U)\ge\ell+(U-h)/2\).

Before the subsequent service of \(\ell\), continuity provides \(v\ge U\)
with \(p(v)=\ell+(v-h)/2\). Release a request at \(\ell+v-h\).
The offline path extends right and finishes at \(v\). Online service
requires at least \(3(v-h)/2\) more time. Since
\((v-h)/v\ge(U-h)/U=(B-\ell)/U\), the ratio is at least \(c\).
\end{proof}

\subsection{Forcing the first visit to the right}
Define
\begin{align}
 u&=2-q,\quad M_0=2q+\gamma u,\quad
 h_-=(M_0+1-\gamma)/2,\quad h_+=(M_0+\gamma)/2, \notag\\
 f&=\frac{1-(2-\gamma)q}{2\gamma-1},\qquad \delta_0=1/10.
                                                        \label{eq:lowerconst}
\end{align}
Numerically \(h_-\simeq1.0480,\ h_+\simeq1.2068,\ f\simeq1.7719\).
Appendix~\ref{app:lower} records rational bounds for the parameter
comparisons below. Assume for contradiction that every input of at most
four requests has ratio strictly below \(c\).

If the empty-prefix trajectory at time 1 is at or to the right of
\(\gamma\), release \((1,0)\) alone. The offline cost is 1 and the online
cost is at least \(1+\gamma=c\). Otherwise release \((1,1)\). On this
prefix alone the server must reach 1 before \(c\). Since
\(1+p(1)<1+\gamma<M_0<2\), it crosses \(h+p(h)=M_0\) before serving 1.
Use the first such crossing, put \(x=p(h)\), and release \((h,q)\).
The inequalities \(x\le p(1)+h-1\) and \(h+1-x<c\) imply
\begin{equation}
 h_-\le h<h_+,\qquad x=M_0-h.                          \label{eq:hrange}
\end{equation}
The offline path \(0\to1\to q\) finishes at \(u\), since \(h_+<u\).

Suppose the server serves \(q\) first, at \(s\). We have
\(s-q\ge h+x-2q=\gamma u\). If \(s\ge u\), write \(s'=s\).
Otherwise release a second request at \(q\) at time \(u\).
The far point is still pending, since the earliest arrival there after
serving \(q\) is at least \(1+\gamma u>u\). Visiting 1 before the new
copy would finish no earlier than
\[
 u-p(u)+2-q\ \ge\ (s-q)+2-q\ \ge\ cu ,
\]
where \(p(u)\le q+u-s\). Offline still finishes by \(u\). Thus the
second copy is served at some \(s'\ge u\) before 1. Service at the
instant of its release is included. In either case
\(s'-q\ge2-2q\ge 2\gamma-\gamma Y\).
Apply Lemma~\ref{lem:mid} with \(B=1,\ell=q,y=Y\). Its offline paths are
available since \(u=1+k\) and \(Y<q\). This contradicts the assumption.
Hence the two-request trajectory serves 1 before \(q\), at a time
\(\zeta\ge h+1-x=2h+1-M_0\ge2-\gamma\).

\subsection{\texorpdfstring{An early visit, \(\zeta\le f\)}{An early visit}}
Release \((\zeta,\zeta)\) and set \(B=\zeta\). A feasible offline
trajectory waits at \(q\) until \(h\), passes 1, and reaches \(B\) at
\(h+B-q\). We use
\begin{equation}
 h-q\le kB,\qquad x\le (B+q)/2,\qquad
 \tfrac32(B-q)\ge\gamma(h+B-q).                        \label{eq:early}
\end{equation}
For each inequality it suffices to insert \(B=2h+1-M_0\) and then
\(h=h_-\). The respective margins increase with \(h\), with slopes
\(2k-1,\,2,\,3-3\gamma\). The endpoint margins are positive.
Also \(B>h\). Lemma~\ref{lem:order} forces \(q\) to be served before
\(B\), or ends the construction. At that service time \(s\) we have
\(s-q\ge\zeta+1-2q\).

Take \(y=\min(q/\zeta,Y)\) in Lemma~\ref{lem:mid}. When \(q/\zeta\le Y\),
the required clock follows from
\(1-(2-\gamma)q-(2\gamma-1)\zeta\ge0\), which is exactly \(\zeta\le f\).
When \(q/\zeta>Y\), it suffices that
\(1-2q-(2\gamma-1-\gamma Y)\zeta\ge0\). Its left side is decreasing,
and at \(\zeta=q/Y<f\) it coincides with the previous margin.
The first inequality of~\eqref{eq:early} supplies the cheap offline
prefix. The path that goes directly to \(B\) at time \(B\) serves 1 on
the way and serves \(q\) before reaching \(yB\) on the way back.
Finally \(q<B/2\). Lemma~\ref{lem:mid} ends this branch with at most
one more request.

\subsection{\texorpdfstring{A late visit, \(\zeta>f\)}{A late visit}}
At \(t=\zeta+\delta_0\), observe \(X=p(t)\) and release \((t,R)\) with
\begin{equation}
 R=\frac{t+X-(2-c)q-ch}{\gamma}.                       \label{eq:lateright}
\end{equation}
Here \(1-\delta_0\le X\le1+\delta_0\), and \(q\) is still pending.
The offline path from \(q\) at \(h\) reaches \(R\) at \(O=h+R-q\).
It serves both right requests because \(R\ge1,\ O\ge t\). In fact
\(R>X\). The justification for these bounds is given below.

Serving \(q\) first now costs at least \(t+X+R-2q=cO\) by
\eqref{eq:lateright}. Otherwise let \(t_R\) denote the service time at
\(R\). Since the adversary can stop,
\[
 t_R<cO-(R-q)\le h+2(R-q),
\]
using \(\gamma h\le(2-\gamma)(R-q)\). At \(t_R\) the server is therefore
above the line \(q+(v-h)/2\), and at the subsequent visit to \(q\) it
is below. Take any intervening intersection \(v\). The route through \(R\)
from \((t,X)\) gives
\[
 \tfrac32(v-h)\ \ge\ t-h+2R-X-q.
\]
The inequality \(2t-2h+R-2X+q\ge0\) ensures \(v-h\ge R-q\).
Release \((v,q+v-h)\). Extending the offline path from \(R\) reaches
this new site precisely at \(v\). The online server needs at least another
\(3(v-h)/2\). To obtain \(3(v-h)/2\ge\gamma v\), it suffices that
\begin{equation}
 \frac{3/2-\gamma}{3/2}\,(t-h+2R-X-q)\ge\gamma h.      \label{eq:lastmid}
\end{equation}

For completeness, the endpoint computations in this branch have a common
extremal choice. At \(\zeta=f,\ h=h_+,\ X=1-\delta_0\) the value of \(R\)
is \(R_0=(f+1-(2-c)q-ch_+)/\gamma\), and
\[
 R_0-1=-\frac{\poly(c)}{4c(c-1)(2c-3)}=0 .
\]
The expression for \(R\) is minimized there. The same choice minimizes
\(R-X\) and \(O-t\), giving respectively \(\delta_0\) and
\(h_+-q+1-f-\delta_0>0\). The bound on \(\gamma h\) follows by using
\(h_+,R_0\). Both remaining margins are smallest in \(\zeta,h\) at
\(f,h_+\). In \(2t-2h+R-2X+q\) the coefficient of \(X\) is
\(1/\gamma-2<0\), so use \(X=1+\delta_0,\ R=1+2\delta_0/\gamma\).
In~\eqref{eq:lastmid} the coefficient of \(X\) inside the parentheses
is \(2/\gamma-1>0\), so use \(X=1-\delta_0,\ R=1\).
Both resulting margins are strictly positive.

Every branch uses the first two requests, at most one repeated left or new
right request, and at most one terminal request. The initial origin test
uses only one. This proves the lower bound in Theorem~\ref{thm:main}.
The same coefficient applies to a competitive guarantee with an additive
constant. For any scale \(B_0>0\), run the adversary in units of \(B_0\)
against the actual algorithm. The resulting optimum is at least \(B_0\).
Letting \(B_0\) grow excludes every smaller multiplicative coefficient,
including for algorithms whose decisions depend on absolute time.

\section{The online algorithm}\label{sec:policy}
At a release the server reorders its targets only if the new site is
outside the interval spanned by its position and the outstanding sites.
A new right endpoint starts a trip. A new left endpoint determines
which extreme is visited first. On a right-first trip a short
range of left locations can also delay the outward departure.

Write \(u_+=\max\{u,0\}\). Keep \(c,\gamma,b,w\) as above and define
\begin{align}
 \beta&=2-c, &\alpha&=2c-3, &\kappa&=3-c,
     &e&=2/25, &h_0&=(1+c)/2, \notag\\
 a&=(2c-1)/\kappa, &z&=(1+c)/\kappa, &d&=\gamma a,
     &g&=1+\gamma z, &j&=2\gamma/\kappa.             \label{eq:constants}
\end{align}
Set \(\lambda=2-w=q,\ \eta=((5-c)w-4-d)/2,\ f=(1-\kappa\lambda)/\alpha\).
Thus \(1<w<a<b,\ \lambda<1/2,\ c<f<2\). In this section \(h_0\) is a
fixed coefficient, independent of the release time \(h\) used in the
adversary.

\subsection{Endpoints and motion}
At a release let \(I\) be the closed interval spanned by the current
position and all outstanding sites immediately before the release. A
request strictly to the right or left of \(I\) is a new right or left
endpoint, respectively. Every other request is interior, including one
at the current position. Interior requests update the history and can end
protection as specified below. They leave the itinerary in force.
Every eligible site encountered on the path is served immediately. Remove
served targets from the itinerary.

When idle, a server below \(p=t/2\) moves right at unit speed until it
meets that line. A server above it waits. On the line it moves at speed
\(1/2\). At a common event time, first serve old requests at the current
site, then update existing window and expiry events, then process the
effective releases in fixed order. Each such release sees the result of
the previous ones. In particular it can serve immediately.

\parthead{A new right endpoint}
At the release of \(R\), write \(v=R+\Delta\), \(P=p(v)\), and
\(S=(2c-1)R+c\Delta\). Cancel
the previous endpoint constraints. Mark \(R\) active until served or
replaced. If an outstanding site lies strictly left of \(P\), take the
leftmost such site as first target and \(R\) as second. Otherwise the
only target is \(R\). While \(t-p(t)<\gamma R\), move left at unit
speed. This initial sweep ends at
\begin{equation}
 \tau=\max\{v,(v+P+\gamma R)/2\}.                       \label{eq:sweep}
\end{equation}
At \(\tau\), follow the current itinerary. A new right endpoint can
interrupt this initial sweep. Other releases can change the itinerary
while the sweep runs. Upon serving the active endpoint, cancel its
constraints and proceed to the leftmost outstanding site if there is one.

\begin{figure}[tb]
\centering\includegraphics[width=.79\linewidth]{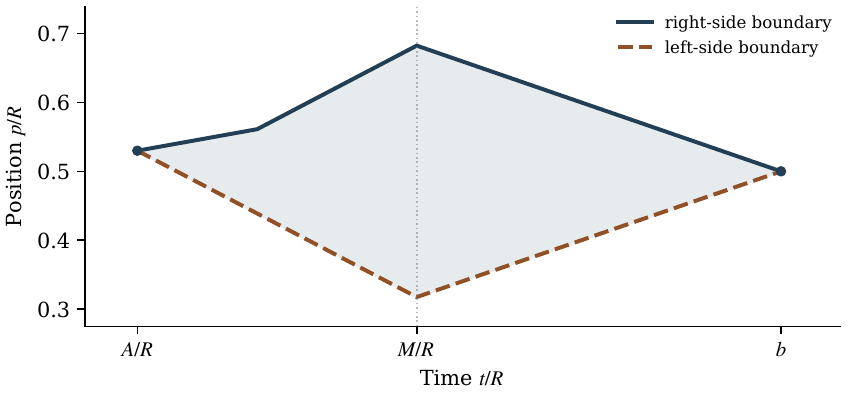}
\caption{The two boundary curves for \(R=1,\Delta=0\) and a qualifying
old request at \(y=0\). The admissible path is below the dashed curve
after a left selection, or above the solid curve after a right selection.
The two sides meet at opening and at closure.}\label{fig:window}
\end{figure}

\parthead{A window for selecting a side}
Create a window precisely when \(\Delta<(b-2)R\). Set
\(A_0=aR+z\Delta\) and \(M=2R+\Delta\).
At the birth of \(R\), let \(Y(h)\) be the smallest site of a previously
processed request \((s_y,y)\) with \(s_y-y\ge h\), or \(+\infty\) if
there is none. Earlier releases in the same batch count. The window
has a witness precisely when
\begin{equation}
 \Delta\le eR,\qquad y=Y(\Delta+eR)\le R/3.             \label{eq:witness}
\end{equation}
With such a witness, set
\begin{align}
 N&=2R-y+\Delta,\qquad
 V(t)=\beta t-\Delta-\min\{eR,\gamma(N-t)_+\}, \notag\\
 A&=A_0+\min\{eR/\kappa,\gamma(N-A_0)_+/2\}.            \label{eq:opening}
\end{align}
Without a witness, take \(V(t)=\beta t-\Delta\) and
\(A=A_0\). At \(A\) select the left side if \(p(A)<V(A)\), and the right
side otherwise. The selected side restricts the path as follows.
\begin{center}
\begin{tabular}{@{}lll@{}}
\toprule
Time & Left side & Right side\\
\midrule
\(A\le t\le M\) & \(p(t)\le S-t\) & \(p(t)\ge V(t)\)\\
\(M\le t<bR\) & \(p(t)\le\gamma t-R\) & \(p(t)\ge2R-\gamma t\)\\
\bottomrule
\end{tabular}
\end{center}
The formulas agree at \(M\). At \(bR\) release the restriction.
Figure~\ref{fig:window} shows one window for which an earlier request
changes the opening time.

\parthead{Protection before the window}
If there is a window and \(Y(\eta R)>\lambda R\), the endpoint is initially
\emph{protected}. Protection ends at \(wR\) or upon the first subsequent
release at a site at most \(\lambda R\), whichever occurs first.
A small previously released site can force the offline server to spend
enough time to pay for a delayed return to \(R\). In its absence,
protection limits how far the online server can travel left before the
window opens.
Let \(m\) be the least site processed since and including the release of
\(R\), retaining sites already served and including the current release.
Set
\begin{equation}
 J=jR+z\Delta,\qquad F=\max\{J,\gamma(2R-m)+c\Delta\}.   \label{eq:frontier}
\end{equation}

\subsection{A new left endpoint}\label{sec:leftdecision}
Cancel the previous extra wait. If there is no active right endpoint,
go to \(\ell\) directly. Otherwise update \(m\) and protection with the
current release, and put \(x=p(t)\), \(K=t+x\).
If protection is still active and \(K-2\ell\ge F\), choose \(R,\ell\).
This \emph{special} decision can occur only before opening and only for
\(\ell>\lambda R\).

For an ordinary decision, use the following table. A true condition
chooses \(R,\ell\), and a false one chooses \(\ell,R\).
The gate used in two rows is
\[
 \begin{cases}
 K\ge S, & \ell\le\lambda R,\\
 t>h_0R\ \text{and}\ K\ge2R, & \ell>\lambda R .
 \end{cases}                                             \tag{G}\label{eq:gate}
\]
Before opening, the divider \(B(t)\) is \(\beta t\) during protection,
\(\beta t-\Delta\) outside protection for \(t<3R/2\), and \(V(t)\)
otherwise.
\begin{center}
\begin{tabular}{@{}ll@{}}
\toprule
State at the release of \(\ell\) & Choose the right endpoint first if\\
\midrule
No window scheduled & \(2x>R+\ell\) and \eqref{eq:gate} holds\\
Before opening, \(\ell\le\lambda R\) & \(K\ge S\)\\
Before opening, \(\ell>\lambda R\) & \(x>B(t)\) and \eqref{eq:gate} holds\\
Window open, \(A\le t<bR\) & the selected side is right\\
Window closed, \(t\ge bR\) & \(2x>R\)\\
\bottomrule
\end{tabular}
\end{center}

\parthead{When a right-first trip waits}
Put \(\theta=\lambda+f-c\), so \(\lambda\approx0.3260\) and
\(\theta\approx0.4391<1/2\). Only \(\lambda R<\ell<\theta R\)
can start an extra wait. For such a right-first decision, set
\(E=x+(f-1+\lambda)R-\ell\). If \(t<E\), keep \(p(u)\le x\) until
\(E\) or the next exterior decision, whichever occurs first. Move toward
the chosen target at maximum permitted speed, following a boundary
when it limits progress.

\parthead{Why the tests suffice}
During the initial sweep, \(t+p(t)=v+P<2R+\Delta<S\). After the sweep
\(t-p(t)\ge\gamma R\), since this quantity is nondecreasing. Thus
\(K\ge S>2R\) already implies \(2t\ge K+\gamma R>2h_0R\).
Before opening a request at \(\ell\le\lambda R\) ends protection.
For \(t<3R/2\), a position \(x\le\beta t-\Delta\) gives
\(K\le\kappa t-\Delta<S\). For \(3R/2\le t<A\), \(x\le V(t)\) gives
\(K\le t+V(t)<A+V(A)=S\) by monotonicity and
Lemma~\ref{lem:geometry}. Hence the near row needs only \(K\ge S\).

On the selected right side, \(K\ge S\) at opening. The sum of time
and the right boundary position is continuous and nondecreasing on
both pieces of the window, so the gate holds throughout a right
selection. After closure, \(2x>R\) gives \(K>(b+1/2)R>S\), using
\(\Delta<(b-2)R\) and \(\gamma b=3/2\). With no window the right
endpoint is nearer precisely when \(2x>R+\ell\).

Finally, the initial sweep can only move left. Once it ends, the server
can cross its decision position \(x\) to the right only at or after
\(x+\gamma R\). Thus, over the entire band \(\lambda R<\ell\le R/2\),
any such crossing on the trip occurs at or after \(x+H(R,\ell)\), where
\begin{equation}
 H(R,\ell)=\gamma R+(\theta R-\ell)_+
          =\max\{\gamma R,(f-1+\lambda)R-\ell\}.        \label{eq:hold}
\end{equation}
For \(\ell\ge\theta R\) the sweep already enforces this time. For
\(\lambda R<\ell<\theta R\) it is exactly \(E\). The point
\(\ell=\lambda R\) belongs to the near row. Each reduction applies
with the history at one event fixed. Induction over the ordered events
therefore preserves the trajectory, including within simultaneous releases.

\parthead{Implementation}
The algorithm can be run at the event times. Between two releases,
services, or prescribed breakpoints, the target is fixed and the active
bounds are affine. Compute the first intersection of a motion segment with
a pending site, a bound, or the idle line. At contact, move at the prescribed
slope until the next change. Each release introduces constantly many sweep,
opening, boundary, expiry, and target changes. Each service removes an
outstanding request. On a fixed affine piece the first contact with a
wall persists or the server moves away immediately. A binding extra wait is
strictly clear of the opposing wall, as shown below. There are \(O(n)\)
events for \(n\) requests. A single scan at a right-endpoint birth
returns both values of \(Y\) when needed. Scanning the pending sites gives
\(O(n^2)\) arithmetic operations and comparisons and \(O(n)\) storage
in the real-arithmetic model. For rational inputs this implementation
also has polynomial bit complexity. In the basis \(1,c,c^2,c^3\),
an affine event calculation uses additions and multiplication by members
of a fixed finite set of field elements. This set includes the inverses
of the nonzero differences between segment slopes. These operations have
rational coefficient matrices of bounded norm with a common constant
denominator \(D_*\). Start with the product of the input denominators
as a common denominator. After \(m\) operations a common denominator
divides this product times \(D_*^m\), and the numerator lengths grow by
at most \(O(m)\) bits beyond the input length. Sign comparisons of
field elements of fixed degree take polynomial time in these lengths.

\section{Travel times and the position of the server}\label{sec:motion}
Two quantities track travel on the ray. Unit-speed travel to the left
keeps \(t+p(t)\) constant, and unit-speed travel to the right keeps
\(t-p(t)\) constant. The latter quantity is nondecreasing on every feasible
trajectory. These facts let us follow a left request even when the far
endpoint changes several times.

\subsection{Geometry of a window}
For an active window define \(D=2A-S\) and \(D_0=dR+g\Delta\).
\begin{lemma}\label{lem:geometry}
The window satisfies \(v<A<M<bR,\ cR<A,\ wR<A\), and \(A+V(A)=S\).
We have \(D\ge D_0\). If \((s,\ell)\) is a past request satisfying
\(\Delta\le eR,\ 3\ell\le R,\ s-\ell\ge\Delta+eR\), then
\begin{equation}
 D\ge(d+2e/\kappa)R+g\Delta
 \quad\hbox{or}\quad D\ge\gamma(2R-\ell)+c\Delta .       \label{eq:enhanced}
\end{equation}
Every point \((u,p)\) on the boundary of a left selection satisfies
\begin{equation}
 D\le u-p,\qquad u-p+R\le(b+1/2)R=cwR.                  \label{eq:wallclock}
\end{equation}
On the boundary of a right selection \(u-p\ge D\).
\end{lemma}
\begin{proof}
Without a witness, solve \(S-A=\beta A-\Delta\), giving \(A=A_0\)
and \(2A_0-S=D_0\). In the presence of a witness the opening can be on
three pieces. If \(N\le A_0\) the correction vanishes. Otherwise
\(A-A_0\) is \(eR/\kappa\) or \(\gamma(N-A_0)/2\). Substitution in
\eqref{eq:opening} gives \(A+V(A)=S\) in each case. In the former
positive case \(D=D_0+2eR/\kappa\). In the latter \(D=\gamma(2R-y)+c\Delta\).
This expression is at most \(D_0\) when \(N\le A_0\).
Since \(y\) is the least qualifying site, \(y\le\ell\), proving
\eqref{eq:enhanced}. The opening comparisons follow from
\(\Delta<(b-2)R\) in the plain case and \(\Delta\le eR\) for a corrected
opening (the three substitutions are recorded in Appendix~\ref{app:checks}).
Along the left boundary, \(u-p\) increases from \(D\) to
\((b-1/2)R\) at closure, since \(\gamma b=3/2\).
The right boundary has speed at most one, so its \(u-p\) is nondecreasing.
\end{proof}

Independently of the choice of side, the server satisfies
\begin{equation}
 cp(t)\le t.                                              \label{eq:pace}
\end{equation}
To see this, start at zero and consider an active endpoint from its birth.
During a positive sweep \(p\) decreases and \(t-p\le\gamma R\). At its
end \(t-p=\gamma R\). If the sweep is skipped, the inequality
\(t-p\ge\gamma R\) already holds. It persists afterward, so \(p\le R\)
implies \(cp\le t\). The sweep stays on the ray, since its turning
position is \((v+P-\gamma R)/2\ge0\), and finishes before a scheduled
opening. With no active endpoint a nonidle server travels left. The idle
rule preserves~\eqref{eq:pace}. This also proves
\begin{equation}
 p(t)\le\max\{t/2,\ \text{largest site processed by time }t,\ 0\}.
                                                           \label{eq:extent}
\end{equation}
When an endpoint is active it bounds \(p\). At idle times the server can
increase its position only up to \(t/2\).

\subsection{A pending minimum and the first leg}
Write \(L(t)=\max(\{0\}\cup\{s_i-x_i:\ i\text{ processed by }t\})\).
At a release time, statements about the pre-release path use the history
just before that release.
\begin{lemma}\label{lem:trace}
The following statements hold on every prefix of the algorithm.
\begin{enumerate}
\item A first leg to the left encounters no positive delay from a right
      boundary. A first leg to the right can be delayed by the initial
      sweep or the extra wait. Its wall does not increase its travel time.
\item At any \(u\) let \((s,\ell)\) be the earliest outstanding copy at
      the minimum pending site, with \(\ell<p(u)\). Put \(K=u+p(u)\),
      \(x=p(s)\). Then
      \begin{equation}
       4(K-2\ell)\le 11(s-\ell).                          \label{eq:age}
      \end{equation}
      If its decision was left-first then \(K\le s+x\). Otherwise, with
      \(U\) the right endpoint at that decision, \(p(u)\le U\) and \(K\)
      satisfies at least one of the bounds
      \begin{align}
       K&\le s+2U-x,                                      \label{eq:freeclock}\\
       K&\le(1+c)U,                                       \label{eq:baseclock}\\
       K&\le(1+f)U,\qquad \lambda U<\ell\le U/2.          \label{eq:holdclock}
      \end{align}
      If the decision was left-first, ordinary right-first, or special
      right-first with~\eqref{eq:freeclock}, then
      \begin{equation}
       K+p(u)/16\le2s+\ell.                               \label{eq:credit}
      \end{equation}
\item The lower position bound \(p(t)+L(t)\ge\beta t\) holds everywhere.
      Throughout protection \(t-p(t)\le F<D_0\).
\end{enumerate}
\end{lemma}
\begin{proof}
We use induction over releases, services and the intervening affine pieces.
The assertions are initially true at zero. At a new right endpoint we use
only motion that has already occurred to establish its initial protection
bound. Before updating the age of a newly pending left request we establish
its first-leg assertion using the protection bound at that decision.
We give the estimates in the order needed at such events.

\parthead{Starting protection}
Consider a protected birth at \(v=R+\Delta\). Trace \(t-p(t)\) backwards
over unit-speed rightward pieces, on which it is constant. At any contact
with a window of an old right endpoint \(U\), the four boundary formulas
give \(10p(t)\ge t\). On the right expansion use
\(p\ge\beta t-\delta-eU,\ t\ge aU+z\delta,\ \delta\le(b-2)U\),
where \(U+\delta\) was the old birth time. The other three cases use the
corresponding affine boundary. During a binding sweep or wait we have
\(t-p\le(f-1)U<0.9t\). Idle waiting or motion on the idle line gives
\(p\ge t/2\). Thus these pieces contribute at most \(0.9v\).
On another leftward piece a pending minimum \(y\) supports the bound
\eqref{eq:age} from the previous prefix. If \(y\le\lambda R\), protection
implies \(s_y-y<\eta R\), hence
\(t-p\le t+p-2y<(11/4)\eta R\). If \(y>\lambda R\), then
\(t-p\le v-\lambda R\). Each of \(0.9v,(11/4)\eta R,v-\lambda R\)
is strictly below \(J\). This proves \(v-P<J\). If the endpoint is
born with a pending left minimum \(y<P\), the same low-site age estimate
gives \(v+P-2y<J\). In the high-site case use
\(P\le v/c,\ y>\lambda R\), which also gives the strict bound.
At simultaneous announcements one uses the history immediately preceding
the new endpoint, including all earlier members of its batch.

While protected, \(m>\lambda R\) and \(F\) is nondecreasing. Both terms
in~\eqref{eq:frontier} are strictly below \(D_0\). A decision that sends
the server left while protected has \(s+x-2\ell<F\), since the special
test would otherwise send it right. The same inequality for a carried
minimum at birth was proved above. During that leftward leg
\(t-p(t)\le s+x-2\ell\) until service. A unit-speed rightward leg
preserves its initial \(t-p\), and a binding sweep or wait gives
\(t-p\le(f-1)R<J\). Together these observations continue \(t-p\le F\)
through the current piece. Protection ends before a window opens.

\parthead{Feasibility of a first leg}
At right-endpoint birth \(v+P<S\) and \(v-P<D_0\). If the first trip
goes left and still has its target pending at \(A\), its constant \(t+p\)
places it strictly below the meeting point \(A+V(A)=S\). It selects the
left side, where it can continue at speed one. If the trip goes directly
right and is delayed by a positive sweep, its rightward time minus position
is \(\gamma R<D_0\) and arrival is by \(cR<A\). Without that delay
\(v-P<D_0\) suffices for selection of the right side.

For a new left endpoint choosing ordinary left before opening,
\(t+p<S\). If \(p\le V(t)\), use monotonicity of \(V\) and its meeting
point at \(A\). The other pre-opening dividers use \(t<3R/2\) or
\(t<wR\) in their respective cases. A near-site right preference denied by
\eqref{eq:gate} also has \(t+p<S\). Denial due to \(t\le h_0R\)
or \(t+p<2R\) gives \(t+p\le32R/15<S\) by~\eqref{eq:pace}.
During the window a new left request takes the selected side, so a new
leftward first leg can start only on a left selection.

An ordinary right preference before opening starts above \(V(t)\). Free
motion to the right can keep up with the boundary. A special right
decision before opening has \(t-p\le F<D_0\), so its free rightward
extension is strictly to the right of the opening point. A binding wait
or sweep has \(t-p\le(f-1)R<D_0\). By Lemma~\ref{lem:geometry}, that
clock puts a binding wait strictly above the opposing right boundary,
even if the wait extends beyond \(A\). If the wait determines the
arrival time at \(R\), that time is at most \(fR<M\). A sweep that
determines it gives arrival by \(cR\). A band decision may be made during
the initial sweep, but its ordinary right gate gives \(s+x\ge2U\).
The turning position of that sweep is then at least
\((2-\gamma)U/2>U/2\), so the installing band request remains pending.
During a sweep \(s+x=U+\delta+P\) and \(cP\le U+\delta\). These
inequalities contradict the special gate at every \(\ell>\lambda U\).
Consequently every special decision takes place after its sweep.

\parthead{Following a surviving minimum}
From \(s\) to \(u\) the path stays strictly to the right of \(\ell\),
since a crossing would serve it. A smaller pending request during this
interval would either survive until \(u\) or require crossing \(\ell\)
before \(u\). An earlier pending copy at \(\ell\) would also survive.
Thus \((s,\ell)\) was a strict left exterior announcement, and no later
strict left announcement occurs while it survives as this minimum.
Every right replacement sends the server left to it. There can be only
one detour to the right, the one allowed at \(s\).

With no detour, \(K\le s+x\) by the first-leg assertion. On a detour the
last constraint on the outward portion gives \(t-p\le s-x\),
\(t-p\le\gamma U\), or \(t-p\le H(U,\ell)\). The turning position is at
most \(U\). The following inward trip preserves \(t+p\), and a replacement
can cut the outward portion short. This proves~\eqref{eq:freeclock}--%
\eqref{eq:holdclock}. If \(\lambda U<\ell\le U/2\) and \(p(u)>x\),
the original outward portion crossed \(x\) at or after \(x+H(U,\ell)\)
by~\eqref{eq:hold}. Monotonicity of time minus position gives
\begin{equation}
 u-p(u)\ge H(U,\ell),\qquad p(u)\le U.                   \label{eq:crossed}
\end{equation}
The fact that the old request is still the minimum is essential here.

For an ordinary detour use \(s\ge h_0U,\ cx\le s\) and the applicable
gate in~\eqref{eq:gate}. For a special detour use both
\begin{equation}
 s+x-2\ell\ge\gamma(2U-\ell)+c\delta,\qquad
 s-x\ge\gamma U .                                        \label{eq:specialage}
\end{equation}
For the direct case use \(cx\le s\). Substitution into the alternatives
for \(K\) gives~\eqref{eq:age} and, in the stated cases,
\eqref{eq:credit}. The finite systems are listed in
Table~\ref{tab:age}. For example, with a near gate and a free outward trip,
\(K\le s+2U-x\le2s-\alpha U\), which gives~\eqref{eq:credit} since
\(\alpha>1/16\) and \(p(u)\le U\).

\parthead{The lower bound on position}
Write \(L=L(t)\). When the position is supported by a pending left
minimum, \eqref{eq:age}, \(L\ge s-\ell\), and \(p\ge\ell\) imply
\[
 p+L\ge4t/11\ge\beta t,\qquad 4(t-p-L)\le7L .
\]
During a birth sweep use \(t-p\le\gamma R,\ R\le t\).
During a binding band wait the pending request supplies the same age
estimate. Alternatively use \(L\ge s-\ell\ge R/2\) and
\(t-p\le193R/250\). On a rightward segment of slope at least \(\beta\)
the position bound propagates. Idle waiting takes place at \(p\ge t/2\).

It remains to treat an expanding left boundary, which can carry the
server to the left even when its current target is to the right. Let
\(y_A=p(A)\) and \(L_A=L(A)\). At the opening,
\begin{equation}
 4(A-y_A-L_A)\le3v\quad\text{or}\quad
 4(A-y_A-L_A)\le7L_A.                                  \label{eq:flooralt}
\end{equation}
At birth the first bound follows from the previous position bound and
\(\gamma<3/4\). The same bound holds during the sweep. A supported
piece gives the second bound, and full-speed outward travel preserves
the applicable bound since history can only increase. These cases exhaust
the motion from birth to opening. At a later contact \(t\le M\) we have
\(p=S-t\) and \(p-y_A\ge A-t\). If \(L\le3R/8\), either alternative
in~\eqref{eq:flooralt} implies \(A-y_A-L_A\le3v/4\). Hence
\[
 p+L\ge2A-t-3v/4\ge\beta t
\]
using \(A\ge aR+z\Delta\) and \(t\le2R+\Delta\).
If \(L\ge3R/8\), direct substitution gives
\(p+L\ge S-t+3R/8\ge\beta t\). This proves the final position bound.

The induction uses previously established supported segments when a new
endpoint is born, the current protected clock when a side is chosen,
and the first-leg assertion when updating the age of an outstanding
minimum. It therefore applies after arbitrarily many endpoint replacements.
At a service endpoint the position inequalities extend by continuity,
and processing a release can only increase \(L\).
\end{proof}

\section{Completion after the last exterior request}\label{sec:completion}
Fix the offline comparison path of completion time \(O\). We bound the
actual travel after an exterior decision if no further exterior decision
intervenes. Later interior requests are handled at the end of the section.

\subsection{A new right endpoint carrying a left request}
Let a right endpoint \(r\) arise at \(v\), when the server is at \(p\)
and the minimum outstanding left request is \((s,\ell)\).
Put \(K=v+p\). Unless the sweep continues past service of \(\ell\)
or a left boundary delays the eventual return to \(r\), first-leg
feasibility gives \(T\le K+r-2\ell\). If the sweep continues past
\(\ell\) and determines the finish, its post-sweep clock is \(\gamma r\)
and it reaches \(r\) by \(cr\), before any window opens.

\begin{lemma}\label{lem:freecost}
If \(T\le v+p+r-2\ell\), then \(T\le cO\).
\end{lemma}
\begin{proof}
For the decisions covered by~\eqref{eq:credit}, put \(i=p-\ell\)
and \(j'=r-\ell\), so \(0\le i\le j'\). By~\eqref{eq:pair},
\(O\ge v,\ O\ge s+j'\). Thus
\[
 T\le O+i+j',\qquad T\le2O-j'-i/16.
\]
Since \(j'+i/16\ge17(i+j')/32\), combination gives
\(49T\le81O\), and \(81/49<c\).

The remaining case is a special right detour to an old endpoint \(U\)
in which~\eqref{eq:baseclock} or~\eqref{eq:holdclock} pays for \(K\).
The old right was released at \(U+\delta\le s\). All orders give
\(O\ge2U-\ell\), by~\eqref{eq:pair}. Adding the inequalities
in~\eqref{eq:specialage} gives
\begin{equation}
 2s\ge3\gamma U+\kappa\ell+c\delta.                     \label{eq:date}
\end{equation}
Choose actual service times of \(U,\ell,r\) on the comparison path.
If it serves \(\ell\) before \(U\), we have
\(O\ge s+\max(U,r)-\ell\), using the pair bound for \(r\).
Since \(K\le(1+f)U\) and \(r-c\max(U,r)\le(1-c)U\),
\[
 T-cO\le(2+f-c)U-cs-\beta\ell\le0 .
\]
The last step uses \(\ell\ge\lambda U\), \eqref{eq:date}, and the
identity \(f=c(3\gamma+\kappa\lambda)/2+\beta\lambda+c-2\) from
\eqref{eq:gap}. This is the limiting use of the extra wait.

If the service order is \(U,\ell,r\), then \(O\ge2U+r-2\ell\).
The excess of \(T\) over this bound is at most \(\gamma U\) for
\eqref{eq:baseclock}, and at most \((f-1)U\) for~\eqref{eq:holdclock}.
In the latter case \(O\ge2U-\ell\ge3U/2\) and \(f-1<3\gamma/2\).
In the remaining order \(r\) precedes \(\ell\), so \(O\ge v+r-\ell\).
Here \(2(p-\ell)\le2U-\ell\le O\), giving \(T\le O+p-\ell\le3O/2\).
These comparisons also apply if \(r<U\)
or if visits to \(r=U\) coincide.
\end{proof}

\subsection{Paying for a delayed return}
Write \(R=r,\ v=R+\Delta\). The leftward first leg is free up to service
of \(\ell\). A left boundary that actually delays the subsequent rightward
leg must therefore have a first contact satisfying
\begin{equation}
 D\le K-2\ell,\qquad K\le v+p.                          \label{eq:contact}
\end{equation}
Here \(K=v+p\) suffices. If continued sweeping after service of \(\ell\)
sets the rightward clock, that clock is \(\gamma R<D\) and cannot cause
this contact. If \(O\ge wR\), the last contact gives
\(T\le(b+1/2)R=cwR\le cO\) by~\eqref{eq:wallclock}. We show that every
possible contact is covered by this payment.

\begin{lemma}\label{lem:freshwall}
At a new right endpoint carrying a left minimum, an actual left-boundary
delay on the return implies \(O\ge wR\).
\end{lemma}
\begin{proof}
Assume \(O<wR\). Always \(D\ge D_0,\ O\ge s+R-\ell\).
If \(\ell\) was originally assigned left-first, then
\(D\le s+x-2\ell\le(1+1/c)(s-\ell)\), where \(x=p(s)\).
It follows that \(O\ge(1+cd/(1+c))R>wR\). For an original right-first
decision let \(U\) be its active right endpoint. When \(\ell\ge U/2\),
\(K-2\ell\le v+p-2\ell\le v<D_0\). Two cases remain.

\parthead{The band \(\lambda U<\ell\le U/2\)}
If the server is to the right of its old decision position \(x\), use
\eqref{eq:crossed}. In particular
\begin{align}
 \alpha v+\kappa\ell-p
 &\ge \alpha H(U,\ell)+\kappa\ell-(1-\alpha)p \notag\\
 &\ge (\kappa-\alpha)(\ell-\lambda U)+(1-\alpha)(U-p)>0,
                                                          \label{eq:strict}
\end{align}
where \(\alpha f+\kappa\lambda=1\). Also \(v\ge5(p-2\ell)\).
For the latter inequality use \(v-p\ge(f-1)U-(\ell-\lambda U)\),
\(p\le U\), and \(f-5+10\lambda>0\).
Under~\eqref{eq:contact}, \(U\le s\), \(v-p\ge\gamma U\) and the
baseline \(D_0\) imply all three qualifications
\begin{equation}
 \Delta\le eR,\qquad 3\ell\le R,\qquad s-\ell\ge\Delta+eR.  \label{eq:qual}
\end{equation}
The precise linear implications for this case and those below appear in
Table~\ref{tab:fresh}. Apply Lemma~\ref{lem:geometry}. The constant
alternative in~\eqref{eq:enhanced} gives \(D>6v/5\ge K-2\ell\).
The other alternative and~\eqref{eq:contact} require
\(p\ge\alpha R+\kappa\ell+\gamma\Delta\), contrary to~\eqref{eq:strict}
because \(\gamma\ge\alpha\). The strictness in~\eqref{eq:strict} is
needed even when \(p=U\) and \(\Delta=0\).

If \(p\le x\), use \(cp\le cx\le s,\ \ell\ge\lambda U,\ p\le U\)
and \(s-\ell<(w-1)R\). With~\eqref{eq:contact} these give
\eqref{eq:qual}. Either alternative in~\eqref{eq:enhanced}, together
with the same inequalities, now gives \(O\ge wR\). This case includes
\(p=x\), where no expiry of the old wait can be inferred.

\parthead{A near request, \(\ell\le\lambda U\)}
Only an ordinary decision could send the server right. If \(U+\delta\)
is its former birth time, then \(s+x\ge(2c-1)U+c\delta\).
The near gate cannot pass during the sweep, because then
\(s+x=U+\delta+P_U\) with \(cP_U\le U+\delta\). Hence
\(s-x\ge\gamma U\), no extra wait is installed, and
\(K\le s+2U-x\). We obtain
\begin{equation}
 2(s-\ell)\ge D+\alpha U+c\delta.                       \label{eq:reserve}
\end{equation}
In the old pre-opening or expansion phase an ordinary right preference
has \(x\ge\beta s-\delta-eU\). The near gate, the cheap offline bound,
and~\eqref{eq:reserve} give all three conditions in~\eqref{eq:qual}.
The constant alternative pays \(O\ge wR\). For the sloping alternative,
\eqref{eq:contact} gives \(U\ge\alpha R+\kappa\ell+\gamma\Delta\).
In particular,
\[
 2(O-cR)\ge\alpha U-\gamma\ell,\qquad
 U\ge\max\{\ell/\lambda,\alpha R+\kappa\ell\}.
\]
The two affine bounds on the right of the first inequality, obtained from
these choices of \(U\), have opposite slopes in \(\ell\). Their maximum
is minimized at \(\ell=\lambda R/f\). Thus
\(O\ge[c+(\alpha-\gamma\lambda)/(2f)]R>wR\).
In the three other phases, the ordinary preference supplies respectively
\(x\ge2U-\gamma s\) (contraction),
\(s\ge bU,\ 2x\ge U\) (closed), or
\(\delta\ge(b-2)U,\ 2x\ge U\) (no window).
With \(D\ge D_0\) each yields \(O\ge wR\) by
Table~\ref{tab:fresh}. This proves the lemma.
\end{proof}

\subsection{A new left endpoint}
Suppose \((t,\ell)\) is released while the right endpoint \(R\), born at
\(R+\Delta\), is pending. Write \(p=p(t)\). The two free route lengths,
including elapsed time, are
\begin{equation}
 T_L=t+p+R-2\ell,\qquad T_R=t+2R-p-\ell.                \label{eq:routes}
\end{equation}
The pair bound gives \(O\ge t\) and \(O+\ell\ge2R+\Delta\).

\begin{lemma}\label{lem:nominal}
The chosen free route in~\eqref{eq:routes} costs at most \(cO\).
If a sweep or a band wait determines the outward arrival of a right-first
trip, the entire trip still costs at most \(cO\).
\end{lemma}
\begin{proof}
For an ordinary left choice in expansion or before opening,
\(t+p\le S\), which gives \(T_L\le c(2R+\Delta-\ell)\).
A denied right preference satisfies the same bound. For an ordinary
right choice with \(p\ge\beta t-\Delta\), we obtain
\(T_R\le\gamma t+(2R+\Delta-\ell)\). In contraction the selected-side
constraints give \(T_L\le ct\) or \(T_R\le ct\), respectively.
After closure use \(t\ge bR,\ \gamma b=3/2\) and the selected half
of the interval. With no window, the preferred nearer side costs at most
\(t+3(R-\ell)/2\). Here \(O\ge bR-\ell\ge b(R-\ell)\).

When a witness changes a right preference, \(t\ge3R/2\) and
\(\Delta\le eR\). Write \((s_y,y)\) for that witness. If the offline
path visits \(R\) before \(y\), then \(O\ge N=2R+\Delta-y\).
If it visits \(y\) first, then its visit to \(R\) is no earlier than
\(R+\Delta+eR\). If \(\ell\) follows \(R\) this gives
\(O+\ell\ge2R+\Delta+eR\). If \(\ell\) precedes \(R\), use
\(t\ge R+\Delta+eR\) for the same bound. Since \(p\ge V(t)\),
\[
 T_R\le \gamma t+(2R+\Delta-\ell)+\min\{eR,\gamma(N-t)_+\}.
\]
When \(y\) is visited first its extra distance pays the last term.
In the other order \(t+(N-t)_+\le O\).

For a special choice put \(B_m=\gamma(2R-m)+c\Delta\).
From~\eqref{eq:pair}, \(O\ge2R+\Delta-m\), since \(m\) is the site of
a request processed at or after the birth of \(R\) (or is \(R\) itself).
Also \(m\le\ell\), and \(t-p\le F\le t+p-2\ell\). If \(F=B_m\),
then \(T_R\le c(2R+\Delta-m)+m-\ell\le cO\).
If \(F=J\), the case \(p\ge\beta t-\Delta\) was already paid. Otherwise
\(\gamma t\le J-\Delta\) and \(2\ell\le\kappa t-\Delta-J\). These
give \(\gamma\ell\le\beta J-\Delta\), whence
\(J+\gamma\ell\le\kappa J-\Delta=2\gamma R+c\Delta\).
Using \(t-p\le J\) in \(T_R\) proves the claim.

When constrained outward travel sets the arrival at \(R\), the route
finishes by \((1+c)R-\ell\) for a sweep and by \((1+f)R-\ell\) for
a band wait. The former is at most \(c(2R-\ell)\) for \(\ell\le R\).
The latter is at most the same quantity for \(\ell\le R/2\).
Serving \(R\) clears the window, so there is no boundary delay on the
subsequent leftward leg. If the sweep already served the second target
and determines the outward arrival, the finish is at most \(cR\).
\end{proof}

\begin{lemma}\label{lem:leftwall}
If the return to \(R\) after a left-first decision encounters a positive
left-boundary delay, then \(O\ge wR\).
\end{lemma}
\begin{proof}
The first contact requires \(D\le t+p-2\ell\).
If \(t\ge wR\), use \(O\ge t\). If a post-birth site is at most
\(\lambda R\), its pair with \(R\) gives \(O\ge2R+\Delta-\lambda R\ge wR\).
A protected left choice has \(t+p-2\ell<F<D\). Thus it remains to
consider a pre-birth witness \((s_y,y)\) with \(y\le\lambda R\),
\(s_y-y\ge\eta R\), and \(t<wR<A,\ \ell>\lambda R\).

Suppose \(O<wR\). Serving \(R\) before \(y\) is impossible since
it would give \(O\ge2R+\Delta-y\). When \(y\) precedes \(R\), offline
service of \(\ell\) before or after \(R\) gives, respectively,
\[
 O\ge t+R-\ell \quad\text{or}\quad O\ge(2+\eta)R-\ell.
\]
An ordinary left preference has \(p\le\beta t-\Delta\).
A denied far-right preference gives \(t+p\le32R/15\) by
Lemma~\ref{lem:trace}. Combine each of the two preference bounds
with each offline order, \(cp\le t,\ t\le O\), and
\(dR+g\Delta\le D\le t+p-2\ell\).
All four systems give \(O\ge wR\) (Table~\ref{tab:left}). For the tight
combination take a left preference and \(O\ge(2+\eta)R-\ell\).
Eliminating \(\ell,p,t\) gives
\((5-c)O\ge(4+2\eta+d)R+(1+g)\Delta\).
By the definition of \(\eta\), the coefficient of \(R\) is \((5-c)w\).
\end{proof}

\subsection{Assembling the bound}
\begin{proof}[Proof of the upper bound in Theorem~\ref{thm:main}]
If the last exterior decision is a new right endpoint with a pending
left minimum, Lemmas~\ref{lem:freecost} and~\ref{lem:freshwall} cover
both the free return and the return delayed by a wall. In the latter case
apply~\eqref{eq:wallclock} at the last blocking contact. If the decision
is a new left endpoint while \(R\) is active, use
Lemmas~\ref{lem:nominal} and~\ref{lem:leftwall}. Lemma~\ref{lem:trace}
accounts for the first leg in both cases.

For a lone new right endpoint, either the sweep sets a finish at most
\(cR\), or the trip finishes by \(v+R-p\). For every preceding request
\((s_i,x_i)\), \eqref{eq:pair} yields \(O\ge R+s_i-x_i\).
Thus \(O\ge R+L(v)\) and the position floor gives
\(v+R-p\le\gamma v+R+L(v)\le cO\).
For a new left endpoint with no active right, the finish is \(t+p-\ell\).
Use \(O\ge t\) when \(p\le t/2\). Otherwise~\eqref{eq:extent} gives
a previously processed site \(U\ge p\), hence \(O\ge2U-\ell\) and
\(p-\ell\le O/2\). In either case \(T\le3O/2\).

At the last exterior announcement these estimates cover all requests
then pending. A later interior release at the current position is served
at once. Otherwise it lies between the current position and some pending
site. The path to that site must cross the newly released point by the
time the site is served. Interior releases preserve the itinerary and
all motion constraints. Inductively the completion bound for the tail
is the maximum of the previous bound and the effective release times,
all at most \(cO\). If there is no exterior announcement, start this
argument with the empty prefix. Empty inputs and inputs with \(O=0\)
finish at zero. Taking \(O=\OPT\) gives the guarantee. On the singleton
\((0,1)\) the server is at \(1/2\) at effective time one, sweeps until
\(c/2+1/4\), and first reaches 1 at \(c\). Offline reaches it at one.
\end{proof}

\section{Conclusion}
The visit time that separates the adversary's two rightward continuations
is also the maximum arrival time that the algorithm can afford on a
critical rightward trip. The open threshold for the extra wait makes the
common value attainable. Four requests suffice to determine the value
even when inputs of arbitrary finite length are allowed. The minimum
number of requests needed to force this value and the optimal randomized
ratio against an oblivious adversary are natural further questions.

\appendix
\section{Exact inequalities and proof certificates}\label{app:checks}
This appendix gives the premise systems for the case splits used in
Lemmas~\ref{lem:trace}, \ref{lem:freshwall}, and~\ref{lem:leftwall}.
The real variables in the tables describe a single decision and its
continuation. Each implication is universal over those variables. The
main proof establishes where the premises hold on the online and
offline paths.

\subsection{Surviving left requests}
For Table~\ref{tab:age}, write \(p=p(u)\), \(x=p(s)\), and \(K=u+p\).
Define the age and credit conclusions
\[
 {\cal A}:\ 4(K-2\ell)\le11(s-\ell),\qquad
 {\cal C}:\ K+p/16\le2s+\ell .
\]
The direct case assumes \(0\le\ell\le x,\ cx\le s\le u,\ K\le s+x\).
On a detour, \(0\le p\le U\), and the three possible bounds on \(K\) are
\[
 \mathrm{F}:\ K\le s+2U-x,\qquad
 \mathrm{B}:\ K\le(1+c)U,\qquad
 \mathrm{H}:\ K\le(1+f)U,\ \lambda U\le\ell\le U/2 .
\]
The ordinary cases use \(0\le\ell\le x,\ cx\le s,\ s\ge h_0U\).
The special case uses \(0\le\delta,\ \lambda U\le\ell\le x\le U\)
and the two inequalities in~\eqref{eq:specialage}.

\begin{table}[htbp]
\centering\small
\caption{Age and credit at a surviving minimum. Each clock listed in
one cell is a separate alternative.}\label{tab:age}
\begin{tabular}{@{}llll@{}}
\toprule
Decision & Additional premise & Clock & Consequence\\
\midrule
Direct & \(K=u+p\le s+x\) & --- & \({\cal A},{\cal C}\)\\
Ordinary, near & \(s+x\ge(2c-1)U\) & F, B, H & \({\cal A},{\cal C}\)\\
Ordinary, far & \(s+x\ge2U,\ \ell\ge\lambda U\) & F, B, H & \({\cal A},{\cal C}\)\\
Special & \eqref{eq:specialage} & F & \({\cal A},{\cal C}\)\\
Special & \eqref{eq:specialage} & B, H & \({\cal A}\)\\
\bottomrule
\end{tabular}
\end{table}

\subsection{Contact after a new right endpoint}
We use \(R,\Delta,v=R+\Delta,D,K,p,s,x,\ell,U,\delta,O\) as in
Lemma~\ref{lem:freshwall}. In particular \(\delta\) dates the old
endpoint \(U\), while \(\Delta\) dates the new one. Assume \(R>0\),
\(\Delta\ge0\), and \(D\ge dR+g\Delta\). Write
\begin{align*}
 {\cal I}&:\quad D\le K-2\ell,\quad K\le v+p,\quad p\le U,\\
 {\cal W}&:\quad \Delta\le eR,\quad 3\ell\le R,\quad
                 s-\ell\ge\Delta+eR,\\
 {\cal P}&:\quad O\ge wR,\\
 E_1&:\quad D\ge(d+2e/\kappa)R+g\Delta,\qquad
 E_2:\quad D\ge\gamma(2R-\ell)+c\Delta .
\end{align*}
In the table, \(O\ge s+R-\ell\), and \({\cal I}\) holds in every
detour case. The moving-band assumptions are
\[
 U\ge0,\quad s\ge U,\quad \ell>\lambda U,\quad
 v-p\ge\gamma U,\quad v-p\ge(f-1)U-(\ell-\lambda U).
\]
The anchored band uses \(p\le x,\ cx\le s,\ \ell\ge\lambda U\).
The near case uses
\[
 U,\delta,\ell\ge0,\quad \ell\le\lambda U,\quad cx\le s,\quad
 s+x\ge(2c-1)U+c\delta,\quad K\le s+2U-x .
\]
For the near case write \(E_0\) for \(x\ge\beta s-\delta-eU\).
Thus a cheap prefix in any of the first three rows involving
\({\cal W}\) supplies a qualifying old request. The choice of the
smallest qualifying site in~\eqref{eq:witness} can only strengthen
\(E_2\).

\begin{table}[htbp]
\centering\small
\caption{Implications at a contact on the return to a fresh endpoint.
An impossible row excludes the contact itself.}\label{tab:fresh}
\begin{tabular}{@{}lll@{}}
\toprule
Previous decision & Additional premise & Consequence\\
\midrule
Direct & \(0\le\ell,\ cx\le s,\ D\le K-2\ell,\ K\le s+x\) & \({\cal P}\)\\
Wide detour & \(2\ell\ge U\) & impossible\\
Band, moving & --- & \({\cal W}\)\\
Band, moving & \(E_1\) or \(E_2\) & impossible\\
Band, anchored & \(O<wR\) & \({\cal W}\)\\
Band, anchored & \(E_1\) or \(E_2\) & \({\cal P}\)\\
Near, early & \(E_0,\ O<wR\) & \({\cal W}\)\\
Near & \(E_0\) and \(E_1\), or \(E_2\) alone & \({\cal P}\)\\
Near, contracting & \(x\ge2U-\gamma s\) & \({\cal P}\)\\
Near, closed & \(s\ge bU,\ 2x\ge U\) & \({\cal P}\)\\
Near, no window & \(\delta\ge(b-2)U,\ 2x\ge U\) & \({\cal P}\)\\
\bottomrule
\end{tabular}
\end{table}

Here is a short certificate for the direct row. The five slacks
\[
 a_1=O-s-R+\ell,\quad a_2=K-2\ell-D,\quad
 a_3=s+x-K,\quad a_4=s-cx,\quad a_5=D-dR-g\Delta
\]
are nonnegative. The following identity expresses the desired slack
as a weighted sum with nonnegative coefficients.
\begin{align*}
 O-wR={}&a_1+\frac{c(a_2+a_3+a_5)+a_4}{c+1}
       +\frac{c-1}{c+1}\ell+\frac{cg}{c+1}\Delta\\
       &+\left(1+\frac{cd}{c+1}-w\right)R .
\end{align*}
At a moving-band contact the strict premise \(\ell>\lambda U\) is used
in~\eqref{eq:strict}. At the covered endpoint \(\ell=\lambda U\) it
is the near row, with its stronger gate, that applies.

\subsection{Contact after a new left endpoint}
In Table~\ref{tab:left}, \(R,\Delta\ge0,\ t\ge R,\ O\ge t,\ cp\le t\),
and \(dR+g\Delta\le D\le t+p-2\ell\). Rows specify the rule that
produced the left turn, and columns specify the offline service order.
The entries are lower bounds for \(O/R\) when \(R>0\).

\begin{table}[htbp]
\centering\small
\caption{Four payments with a pre-birth witness.
Every displayed entry is at least \(w\).}\label{tab:left}
\begin{tabular}{@{}lll@{}}
\toprule
Online premise & \(O\ge(2+\eta)R-\ell\) & \(O\ge t+R-\ell\)\\
\midrule
\(p\le\beta t-\Delta\)
 & \((4+2\eta+d)/(5-c)=w\) & \((3+d-1/c)/2\)\\
\(t+p\le32R/15\)
 & \(2+\eta-16/15+d/2\) & \((3+d-1/c)/2\)\\
\bottomrule
\end{tabular}
\end{table}

For the last column, \(2O\ge t-p+2R+D\) and
\(t-p\ge(1-1/c)t\ge(1-1/c)R\).
For the lower left entry use \(2\ell\le32R/15-dR\).
The upper left equality was derived in Lemma~\ref{lem:leftwall}.

\subsection{Checking the signs at the lower bound}\label{app:lower}
Descartes' rule of signs gives exactly one positive root of \(\poly\).
The certificate isolates \(c\) between consecutive positive multiples
\(l,h\) of \(10^{-20}\) by checking that \(\poly(l)<0<\poly(h)\).
All comparisons in Section~\ref{sec:adversary} reduce to rational
functions of this root. For example, the three left sides minus right
sides in~\eqref{eq:early}, oriented to be positive, have lower bounds
\(0.1819,\ 0.1267,\ 0.1635\) at \(h=h_-\), \(B=2h_-+1-M_0\).
At the extremal choices in the late branch the slack \(O-t\) exceeds
\(0.0089\), the slack \(2t-2h+R-2X+q\) exceeds \(0.7597\), and the
slack in~\eqref{eq:lastmid} exceeds \(0.0119\).
The equality \(R_0=1\) uses \(\poly(c)=0\) exactly.

For a rational function \(N/H\), orient \(H\) to be positive at the
left endpoint \(l\) of the isolating interval \([l,h]\). For each
polynomial \(Q=N,H\), form \(Q(l+z)=\sum_i q_i z^i\).
The rational lower bound \(q_0-\sum_{i\ge1}|q_i|(h-l)^i\)
certifies positivity throughout the interval. The supplement lists
all 34 strict margins, grouped by parameters, initial gate, early visit
and late visit, and verifies each by this rule.

\subsection{Checking the linear implications}
Each remaining algebraic step uses scalar signs and identities in the
ordered field \(\QQ(c)\) or an implication between affine inequalities
with coefficients in that field. Encode an equality by its two weak
inequalities. Append the negation of the claimed consequence to the
premises, keeping a strict row for the negation of a weak conclusion.
Homogenize a constant term by a positive scale if necessary. Write the
resulting rows as \(a_i z\ge0\) or \(a_i z>0\), with \(I_+\) the set
of strict rows. A certificate is a list of weights in \(\QQ(c)\) with
\[
 \mu_i\ge0,\qquad \sum_i\mu_i a_i=0,\qquad
 \sum_{i\in I_+}\mu_i=1 .
\]
Indeed the weighted sum would have to equal zero and be strictly positive.
The list therefore proves the implication also when a time, position or
gate is exactly on its boundary.

The archive accompanying this article contains the row systems, the
sparse weights and a verifier. Products and sums reduce modulo \(\poly\).
The sign of a nonzero reduced field element is determined by rational
interval evaluation with bisection. The position checks comprise 46
claims, the window and new-right-endpoint checks 98, and the cost and
protection checks 96. Of the 240 claims, 191 carry weighted
certificates and 49 are scalar signs or identities. One can verify all
of them without searching for a trajectory or solving a linear program.

\bibliographystyle{elsarticle-num}
\bibliography{references}

@article{aus,
 author={Ausiello, Giorgio and Feuerstein, Esteban and Leonardi, Stefano and Stougie, Leen and Talamo, Maurizio},
 title={Algorithms for the On-Line Travelling Salesman},
 journal={Algorithmica}, volume={29}, number={4}, pages={560--581}, year={2001},
 doi={10.1007/s004530010071}
}

@phdthesis{lipmann,
 author={Lipmann, Maarten},
 title={On-line routing},
 school={Technische Universiteit Eindhoven}, address={Eindhoven},
 year={2003}, doi={10.6100/IR565209}
}

@inproceedings{bjelde17,
 author={Bjelde, Antje and Disser, Yann and Hackfeld, Jan and Hansknecht, Christoph and Lipmann, Maarten and Mei{\ss}ner, Julie and Schewior, Kevin and Schl{\"o}ter, Miriam and Stougie, Leen},
 title={Tight Bounds for Online {TSP} on the Line},
 booktitle={Proceedings of the Twenty-Eighth Annual {ACM--SIAM} Symposium on Discrete Algorithms},
 editor={Klein, Philip N.}, publisher={SIAM}, pages={994--1005},
 year={2017}, doi={10.1137/1.9781611974782.63}
}

@article{bjelde,
 author={Bjelde, Antje and Hackfeld, Jan and Disser, Yann and Hansknecht, Christoph and Lipmann, Maarten and Mei{\ss}ner, Julie and Schl{\"o}ter, Miriam and Schewior, Kevin and Stougie, Leen},
 title={Tight Bounds for Online {TSP} on the Line},
 journal={ACM Transactions on Algorithms}, volume={17}, number={1}, pages={3:1--3:58}, year={2021},
 doi={10.1145/3422362}
}

@article{blom,
 author={Blom, Michiel and Krumke, Sven O. and de Paepe, Willem E. and Stougie, Leen},
 title={The Online {TSP} Against Fair Adversaries},
 journal={INFORMS Journal on Computing}, volume={13}, number={2}, pages={138--148}, year={2001},
 doi={10.1287/ijoc.13.2.138.10517}
}

@inproceedings{bdt,
 author={Balig{\'a}cs, J{\'u}lia and Disser, Yann and Thelen, Linda},
 title={Improved Bounds for Online {TSP} on the Half-Line},
 booktitle={20th Scandinavian Symposium on Algorithm Theory ({SWAT} 2026)},
 editor={Fraigniaud, Pierre}, series={Leibniz International Proceedings in Informatics},
 volume={370}, pages={4:1--4:17}, publisher={Schloss Dagstuhl -- Leibniz-Zentrum f{\"u}r Informatik},
 year={2026}, doi={10.4230/LIPIcs.SWAT.2026.4}
}

@article{shoreline,
 author={Psaraftis, Harilaos N. and Solomon, Marius M. and Magnanti, Thomas L. and Kim, Tai-Up},
 title={Routing and Scheduling on a Shoreline with Release Times},
 journal={Management Science}, volume={36}, number={2}, pages={212--223}, year={1990},
 doi={10.1287/mnsc.36.2.212}
}

@article{bonifaci,
 author={Bonifaci, Vincenzo and Stougie, Leen},
 title={Online $k$-Server Routing Problems},
 journal={Theory of Computing Systems}, volume={45}, number={3}, pages={470--485},
 year={2009}, doi={10.1007/s00224-008-9103-4}
}

@inproceedings{jawgal,
 author={Jawgal, Vinay A. and Muralidhara, V. N. and Srinivasan, P. S.},
 title={Online Travelling Salesman Problem on a Circle},
 booktitle={Theory and Applications of Models of Computation ({TAMC} 2019)},
 editor={Gopal, T. V. and Watada, Junzo}, series={Lecture Notes in Computer Science},
 volume={11436}, pages={325--336}, publisher={Springer},
 year={2019}, doi={10.1007/978-3-030-14812-6_20}
}

@article{tsitsiklis,
 author={Tsitsiklis, John N.},
 title={Special Cases of Traveling Salesman and Repairman Problems with Time Windows},
 journal={Networks}, volume={22}, number={3}, pages={263--282},
 year={1992}, doi={10.1002/net.3230220305}
}

@inproceedings{flowtime,
 author={Krumke, Sven O. and Laura, Luigi and Lipmann, Maarten and Marchetti-Spaccamela, Alberto and de Paepe, Willem E. and Poensgen, Diana and Stougie, Leen},
 title={Non-abusiveness Helps: An {$O(1)$}-Competitive Algorithm for Minimizing the Maximum Flow Time in the Online Traveling Salesman Problem},
 booktitle={Approximation Algorithms for Combinatorial Optimization ({APPROX} 2002)},
 editor={Jansen, Klaus and Leonardi, Stefano and Vazirani, Vijay},
 series={Lecture Notes in Computer Science}, volume={2462}, pages={200--214}, publisher={Springer},
 year={2002}, doi={10.1007/3-540-45753-4_18}
}

@article{flexibility,
 author={Jaillet, Patrick and Lu, Xin},
 title={Online Traveling Salesman Problems with Service Flexibility},
 journal={Networks}, volume={58}, number={2}, pages={137--146},
 year={2011}, doi={10.1002/net.20454}
}

@article{fire,
 author={Feuerstein, Esteban and Stougie, Leen},
 title={On-line single-server dial-a-ride problems},
 journal={Theoretical Computer Science}, volume={268}, number={1}, pages={91--105}, year={2001},
 doi={10.1016/S0304-3975(00)00261-9}
}

@inproceedings{asc,
 author={Ascheuer, Norbert and Krumke, Sven O. and Rambau, J{\"o}rg},
 title={Online Dial-a-Ride Problems: Minimizing the Completion Time},
 booktitle={{STACS} 2000}, editor={Reichel, Horst and Tison, Sophie},
 series={Lecture Notes in Computer Science}, volume={1770}, pages={639--650}, publisher={Springer},
 year={2000}, doi={10.1007/3-540-46541-3_53}
}

@article{smart,
 author={Birx, Alexander and Disser, Yann},
 title={Tight Analysis of the {Smartstart} Algorithm for Online Dial-a-Ride on the Line},
 journal={SIAM Journal on Discrete Mathematics}, volume={34}, number={2}, pages={1409--1443}, year={2020},
 doi={10.1137/19M1268513}
}

@article{openride,
 author={Birx, Alexander and Disser, Yann and Schewior, Kevin},
 title={Improved Bounds for Open Online Dial-a-Ride on the Line},
 journal={Algorithmica}, volume={85}, number={5}, pages={1372--1414}, year={2023},
 doi={10.1007/s00453-022-01061-4}
}

@article{lazy,
 author={Balig{\'a}cs, J{\'u}lia and Disser, Yann and Mosis, Nils and Weckbecker, David},
 title={Tight Analysis of the {Lazy} Algorithm for Open Online Dial-a-Ride},
 journal={SIAM Journal on Discrete Mathematics}, volume={40}, number={1}, pages={260--281}, year={2026},
 doi={10.1137/24M1657833}
}

@article{advance,
 author={Jaillet, Patrick and Wagner, Michael R.},
 title={Online Routing Problems: Value of Advanced Information as Improved Competitive Ratios},
 journal={Transportation Science}, volume={40}, number={2}, pages={200--210}, year={2006},
 doi={10.1287/trsc.1060.0147}
}

@inproceedings{known,
 author={Bampis, Evripidis and Escoffier, Bruno and Hahn, Niklas and Xefteris, Michalis},
 title={Online {TSP} with Known Locations},
 booktitle={Algorithms and Data Structures ({WADS} 2023)}, editor={Morin, Pat and Suri, Subhash},
 series={Lecture Notes in Computer Science}, volume={14079}, pages={65--78}, publisher={Springer},
 year={2023}, doi={10.1007/978-3-031-38906-1_5}
}

@article{gouleakis,
 author={Gouleakis, Themistoklis and Lakis, Konstantinos and Shahkarami, Golnoosh},
 title={Learning-Augmented Algorithms for Online {TSP} on the Line},
 journal={Proceedings of the AAAI Conference on Artificial Intelligence},
 volume={37}, number={10}, pages={11989--11996}, year={2023},
 doi={10.1609/aaai.v37i10.26414}
}

@article{predict,
 author={Hu, Hsiao-Yu and Wei, Hao-Ting and Li, Meng-Hsi and Chung, Kai-Min and Liao, Chung-Shou},
 title={Online {TSP} and Online Dial-a-Ride with Predictions},
 journal={INFORMS Journal on Computing}, volume={38}, number={1}, pages={189--206}, year={2026},
 doi={10.1287/ijoc.2023.0478}
}

@inproceedings{rings,
 author={Bampis, Evripidis and Escoffier, Bruno and Gouleakis, Themis and Hahn, Niklas and Lakis, Kostas and Shahkarami, Golnoosh and Xefteris, Michalis},
 title={Learning-Augmented Online {TSP} on Rings, Trees, Flowers and (Almost) Everywhere Else},
 booktitle={31st Annual European Symposium on Algorithms ({ESA} 2023)},
 editor={G{\o}rtz, Inge Li and Farach-Colton, Martin and Puglisi, Simon J. and Herman, Grzegorz},
 series={Leibniz International Proceedings in Informatics}, volume={274}, pages={12:1--12:17},
 publisher={Schloss Dagstuhl -- Leibniz-Zentrum f{\"u}r Informatik},
 year={2023}, doi={10.4230/LIPIcs.ESA.2023.12}
}
\end{document}